\documentclass[modern]{aastex701}

\usepackage{amssymb}
\usepackage{lipsum}
\usepackage{bm}
\usepackage{amsmath}
\usepackage{wasysym}
\usepackage{cancel}
\usepackage{xspace}
\usepackage{subcaption}
\usepackage{comment}

\newcommand{\pdf}{\mathrm{P}}

\newcommand{\kepler}{\textit{Kepler}\@\xspace}

\newcommand{\emcee}{\texttt{emcee}\@\xspace}

\newcommand{\polychord}{\texttt{PolyChord}\@\xspace}

\newcommand{\elome}{\texttt{el\'om\"e}\@\xspace}

\newcommand{\elomeGit}{\href{https://github.com/davidkipping/elome}{this URL}}

\newcommand{\anvil}{\texttt{anvil}\@\xspace}
\newcommand{\anvilGit}{\href{https://github.com/davidkipping/anvil}{this URL}}

\begin{document}

%\title{A Bayesian Introspection of When and Where We Live: \\
%Observers are Unlikely to Naturally Develop Around M-Dwarfs}

\title{A Computational Free Lunch: Profiling Linear Nuisance Terms in Transit Fits}

\author[orcid=0000-0002-4365-7366,sname='Kipping']{David Kipping}
\affiliation{Columbia University, 550 W 120th Street, New York NY 10027, USA}
\email[show]{dkipping@astro.columbia.edu}

\author[sname='Moynihan']{John Moynihan}
\affiliation{Columbia University, 550 W 120th Street, New York NY 10027, USA}
\email[show]{jm5323@columbia.edu}

\author[0000-0003-4755-584X]{Daniel A. Yahalomi}
\altaffiliation{Juan Carlos Torres Postdoctoral Fellow}
\affiliation{Kavli Institute for Astrophysics and Space Research, Massachusetts Institute of Technology, Cambridge, MA 02139, USA}
\email{yahalomi@mit.edu}

%% Use the \collaboration command to identify collaborations. This command
%% takes an optional argument that is either a number or the word "all"
%% which tells the compiler how many of the authors above the command to
%% show. For example "\collaboration[all]{(DELVE Collaboration)}" wil include
%% all the authors above this command.
%%
%% Mark off the abstract in the ``abstract'' environment. 
\begin{abstract}
The astrophysical model of one or more exoplanet transits can be typically handled with a modest set of parameters (${\sim}\mathcal{O}[10]$), and thus its dimensionality rarely represents a major computational concern in Bayesian inference. However, instrumental and stellar signals are often mixed with that of the transit, potentially leading to significant bloat in dimensionality. Pre-whitening of the data is common, but it fails to propagate the uncertainties and covariances of the nuisance parameters into the final transit posteriors, risking bias and inaccurate marginalized uncertainties. On the other hand, full sampling of the entire parameter volume is often computationally prohibitive. In this work, we demonstrate mathematically how profile likelihoods yields nearly exact transit posteriors and Bayesian evidences for linear nuisance models with fixed, homoscedastic noise and diffuse priors on the nuisance terms. In a test case of twenty \kepler\ transits of HAT-P-7\,b with polynomial trends, we verify this claim and show it reduces the computational cost by nearly three orders-of-magnitude, as well as being unbiased unlike pre-whitening. We also show profiling linear terms can be extended to Gaussian process likelihoods at almost no additional expense. Although profiling has already been enacted in numerous past transit studies, our work formalizes its accuracy and conditions for reliable use.
\end{abstract}

%% Keywords should appear after the \end{abstract} command. 
%% The AAS Journals now uses Unified Astronomy Thesaurus (UAT) concepts:
%% https://astrothesaurus.org
%% You will be asked to selected these concepts during the submission process
%% but this old "keyword" functionality is maintained in case authors want
%% to include these concepts in their preprints.
%%
%% You can use the \uat command to link your UAT concepts back its source.

%% From the front matter, we move on to the body of the paper.
%% Sections are demarcated by \section and \subsection, respectively.
%% Observe the use of the LaTeX \label
%% command after the \subsection to give a symbolic KEY to the
%% subsection for cross-referencing in a \ref command.
%% You can use LaTeX's \ref and \label commands to keep track of
%% cross-references to sections, equations, tables, and figures.
%% That way, if you change the order of any elements, LaTeX will
%% automatically renumber them.

\section{Introduction}
\label{sec:intro}

The astrophysical photometric signal of a transiting planet is most typically modeled with a fairly compact set of parameters, such as planet-to-star radius ratio, transit impact parameters, scaled semi-major axis, orbital period, time of transit minimum and a set of limb darkening coefficients \citep{mandel:2002,seager:2003}. At the time of writing, inference of said parameters is typically conducted using Bayesian inference techniques, such as Markov Chain Monte Carlo (MCMC; \citealt{metropolis:1953}) or Nested Sampling (NS; \citealt{skilling:2004}). In this regard, the relatively modest number of astrophysical parameters $(\sim\mathcal{O}[10])$ is thus a considerable convenience, since Bayesian inference is confronted with the so-called ``curse of dimensionality'' \citep{heavens:2017}. However, this advantage is trivially forfeit if the model includes a large number of additional terms to handle systematics, for which the need becomes ever-greater as one pushes instruments ever-closer to their photon-limits \citep{bakos:2010,cubillos:2017,rustamkulov:2022}

In the case of optimally tuned random-walk MCMC (RWM; see \citealt{roberts:1996}) sampling of a $d$-dimensional Gaussian distribution with a strictly diagonal covariance matrix (i.e. $\pdf(\mathbf{x}) \sim \exp(-\mathbf{x}^2/2 \sigma_0^2)$), the number of MCMC iterations required to reach convergence, $N$, scales linearly with dimensionality i.e. $N \sim d$ \citep{dunkley:2005}. However, target distributions exhibiting curved or covariant degeneracies generally perform worse unless an appropriate reparameterization is employed, and thus the above is merely an asymptotic ideal. For high dimensional problems, alternative sampling approaches can be more efficient. For example, Metropolis-adjusted Langevin sampling, MALA \citep{roberts:1996}, uses gradient information to achieve $N \sim d^{1/3}$ \citep{roberts:2002}. Optimal Hamiltonian Monte Carlo, HMC \citep{duane:1987}, can reach $N \sim d^{1/4}$ but each proposal requires $L \sim d^{1/4}$ leapfrog steps \citep{beskos:2010}. However, the actual computational cost, $C$, is steeper than this, since even evaluating the diagonal of a Gaussian log-likelihood is $\mathcal{O}[d]$. Thus, the computational cost of MCMC methods scales no better than approximately $C \sim d^{4/3}$ in idealized settings, but often much worse without careful selection of tuning parameters.

In contrast to MCMC methods, whose asymptotic computational scaling with dimension has been rigorously characterized, no analogous canonical scaling exists for NS. Nested sampling does not sample from a fixed target distribution, but instead explores a sequence of shrinking constrained priors. Whilst its statistical uncertainty depends only on the information content $H$, which typically scales linearly with dimension \citep{skilling:2006}, the dominant computational cost arises from generating samples subject to hard likelihood constraints. For naive rejection-based schemes, the surviving prior volume contracts as $X \sim e^{-H} \sim e^{-c d}$, leading to an effective exponential scaling of the computational cost with dimension \citep{allison:2014}. Modern NS implementations mitigate this behavior by using more sophisticated constrained sampling strategies, such as slice sampling, achieving approximately polynomial scaling - typically $C \sim d^3$ for well-behaved posteriors - as demonstrated by \polychord\ \citep{handley:2015}. However, the scaling can plausibly be much worse than this in real-world problems, reflecting the geometry and topology of the likelihood contours rather than a generic high-dimensional limit. Accordingly, in very high dimensional problems $(d\gtrsim\mathcal{O}[10^2])$, posterior inference with MCMC often requires large computational investment, and evidence calculations with NS are prohibitive.

Indeed, returning to the study of transits, large dimensional inference problems have long plagued such analyses. For example, in retrieving transit spectra, the most common practice is to first fit the white light curve and then perform a second round of inference on each individual wavelength channel keeping most of the transit shape parameters fixed, but varying the depth (e.g. \citealt{line:2013,deming:2013,kreidberg:2014}). This procedure obviously differs from the rigorous and more straight-forward approach of performing a joint fit of the entire parameter volume at once, and is presumably chosen because the number of wavelength channels is often so large (hence $d\gg1$) that it becomes computationally intractable. However, this workaround leads to formally erroneous posteriors, since each wavelength channel is ``double-dipped'' in the overall inference, and the fixing of shape parameters neglects the covariance structure of the first stage.

A natural solution to this problem is to eliminate the nuisance parameters before sampling, and the oldest such approach is the profile likelihood, in which the likelihood is maximized with respect to the nuisance parameters at each value of the parameters of interest. The idea traces back to the foundations of likelihood-based inference \citep{fisher:1922,fisher:1925}, and has since been developed extensively in the statistics literature; see \citet{berger:1999} for a comparison of profile and integrated (marginal) likelihoods, and \citet{reid:2003,davison:2003,cousins:2024} for modern reviews. In astronomy, analytic marginalization over linear nuisance terms has been employed for cosmological calibration uncertainties \citep{bridle:2002,hadzhiyska:2023}, absorption line continua \citep{tchernyshyov:2019} and radial velocity fitting \citep{wright:2009,pricewhelan:2017}, with pedagogical treatments given by \citet{hogg:2020}, whilst profile likelihoods proper have gained traction in cosmological parameter estimation \citep{planck:2014,nygaard:2023,herold:2025}. In transit analyses specifically, solving for linear baseline terms by least squares at each MCMC step has precedence (e.g. see \citealt{kundurthy:2011}, and \citealt{teachey:2018}), but it is rarely identified as ``profiling'', and the consequences for the resulting posteriors and Bayesian evidences are seldom examined. Indeed, linear systematics models are very common in the transit literature; a common model choice is the product of an astrophysical transit signal, $f(t)$, and a linear systematics model, $g(t)$.

In this short paper, we show that the joint posteriors derived in such a scenario are often nearly exact, and identify the conditions under which this statement holds.

\section{Inference with Profile Likelihoods}
\label{sec:theory}

\subsection{Conventional Bayesian Inference}
\label{sub:conventional}

We begin by defining that we have a time series given by $y(t)$ whose behavior is governed by three distinct processes: i) an astrophysical model describing some phenomenon of interest, $f(t;\boldsymbol{\theta})$, ii) a nuisance model describing all other time-varying phenomena affecting the observations, $g(t;\boldsymbol{\phi})$, and iii) independent, stochastic Gaussian noise, $\epsilon$. Hence, $\boldsymbol{\theta}$ is a vector of the model parameters describing our astrophysical phenomenon of interest, and $\boldsymbol{\phi}$ is a vector of the other nuisance parameters. In what follows, we assume that the nuisance model acts as a multiplicative scaling of the astrophysical model of interest - as is expected for instrumental trends, for example. 

\begin{align}
y(t) = g(t;\boldsymbol{\phi}) f(t;\boldsymbol{\theta}) + \epsilon,
\end{align}

Under our assumption that the noise $\epsilon$, is white and uncorrelated in time, our likelihood function will be the sum of independent Gaussians. For notational convenience, we write that $\mathcal{L} = \pdf(\mathbf{y}|\boldsymbol{\theta},\boldsymbol{\phi})$, such that

\begin{align}
\log\mathcal{L} &= - \frac{n}{2}\log(2\pi) - \tfrac{1}{2} \sum_{i=1}^n \log \sigma_i^2 - \frac{1}{2}\sum_{i=1}^n \Big(\frac{r_i}{\sigma_i}\Big)^2,
\label{eqn:loglike}
\end{align}

where $\mathbf{r}$ is the residuals vector given by $r_i = y_i - g(t_i;\boldsymbol{\phi}) f(t_i;\boldsymbol{\theta})$. One may thus also write that we assume $y_i \sim g(t_i;\boldsymbol{\phi}) f(t_i;\boldsymbol{\theta}) + \mathcal{N}(0,\sigma_i^2)$ i.e. the product of the two models plus some zero-mean Gaussian noise given by the formal errors.

Equipped with a likelihood function, Bayesian inference proceeds by evaluating the posterior probability of a large number of samples, to gradually converge upon the target distribution, where the posterior probability is given by

\begin{align}
\pdf(\boldsymbol{\theta},\boldsymbol{\phi}|\mathbf{y}) &\propto  \pdf(\mathbf{y}|\boldsymbol{\theta},\boldsymbol{\phi}) \pdf(\boldsymbol{\theta}) \pdf(\boldsymbol{\phi}),
\label{eqn:fullposterior}
\end{align}

where we have assumed that the priors on $\boldsymbol{\theta}$ and $\boldsymbol{\phi}$ are independent of one another. Astrophysically speaking, we only care about $\boldsymbol{\theta}$, and thus one may marginalize over $\boldsymbol{\phi}$ to get the joint posterior of interest,

\begin{align}
\pdf(\boldsymbol{\theta}|\mathbf{y}) &\propto \pdf(\boldsymbol{\theta}) \underbrace{ \int  \pdf(\mathbf{y}|\boldsymbol{\theta},\boldsymbol{\phi}) \pdf(\boldsymbol{\phi})\,\mathrm{d}\boldsymbol{\phi} }_{ \tilde{\mathcal{L}}(\mathbf{y}|\boldsymbol{\theta}) }.
\label{eqn:thetaposterior}
\end{align}

where we have labeled the integral as an ``effective'' likelihood function, $\tilde{\mathcal{L}}(\mathbf{y}|\boldsymbol{\theta})$, which will be useful later.

Conventional Bayesian inference proceeds by numerically sampling the target distribution (here the posterior), most commonly using Markov Chain Monte Carlo \citep{metropolis:1953,tegmark:2004}, MCMC, or nested sampling \citep{skilling:2004}.

\subsection{Profile Likelihoods}
\label{sub:profilelikes}

In many cases, we may encounter $\mathrm{len}(\boldsymbol{\phi}) \gg 1$ i.e. the nuisance model has high dimensionality. This leads to the target distribution itself having high dimensionality $(d)$ and can pose significant computational challenges to Bayesian inference.

The profile likelihood (PL) technique provides a way to reduce the effective dimensionality of an inference problem by eliminating nuisance parameters through conditional maximization, whilst treating the parameters of interest as fixed conditioning variables. Under standard regularity conditions — such as local asymptotic normality, and a number of nuisance parameters that is small compared to the number of data points — the resulting profile likelihood yields an accurate approximation to the marginal likelihood shape for the parameters of interest, making it an attractive alternative to full marginalization in many applications. The method can often be incorporated into existing sampling or optimization pipelines with only minor modifications.

We focus on the case of fitting an exoplanet transit model to a sequence of light curves spanning $K$ epochs. Unnormalized photometric time series will exhibit various long-term trends, such that each windowed transit segment will have an arbitrary offset, $\phi_1$, $\phi_2$, ...$\phi_K$. Including these as additional free parameters greatly increases the overall model dimensionality and thus it is common for authors to use linear least squares to alleviate this problem \citep[e.g.][]{kundurthy:2011,teachey:2018}. So for example, an MCMC sampler proposes some planet-star parameters, $\boldsymbol{\theta}_{\mathrm{trial}}$, and then the remaining $\phi$ terms are optimized such that the residual sum of squares for each epoch is minimized. We can write that this act is performed by some optimizer function given by $\boldsymbol{\phi}^{\star}(\boldsymbol{\theta})$:

\begin{align}
\boldsymbol{\phi}^{\star}(\boldsymbol{\theta}) &\in \mathrm{arg}\,\underset{ \boldsymbol{\phi} }{ \mathrm{max} }\,\mathcal{L}(\mathbf{y}|\boldsymbol{\theta},\boldsymbol{\phi}).
\end{align}

Although the pedagogical example above considers the nuisance model to be a simple DC offset, it could of course be any function - including non-linear ones although that would obviously complicate the minimization procedure. Formally, the likelihood function is now modified as

\begin{align}
\mathcal{L}(\mathbf{y}|\boldsymbol{\theta},\boldsymbol{\phi}) \to \tilde{\mathcal{L}}_{PL}(\mathbf{y}|\boldsymbol{\theta}) \equiv \mathcal{L}(\mathbf{y}|\boldsymbol{\theta},\boldsymbol{\phi}^{\star}(\boldsymbol{\theta})).
\end{align}

\subsection{Pseudo Posteriors}
\label{sub:pseudoposts}

A downside of PL is that the inferred posterior of $\boldsymbol{\theta}$ is not formally equivalent to that from full Bayesian marginalization over $\boldsymbol{\phi}$ i.e. $\pdf(\boldsymbol{\theta}|\mathbf{y})$ (see Equation~\ref{eqn:thetaposterior}). Instead, we have a ``pseudo-posterior'', given by

\begin{align}
\pdf_{PL}(\boldsymbol{\theta}|\mathbf{y}) &\propto \pdf(\boldsymbol{\theta}) \mathcal{L}(\mathbf{y}|\boldsymbol{\theta},\boldsymbol{\phi}^{\star}(\boldsymbol{\theta})).
\label{eqn:thetaposteriorPL}
\end{align}

To understand the relationship between $\pdf(\boldsymbol{\theta}|\mathbf{y})$ and $\pdf_{PL}(\boldsymbol{\theta}|\mathbf{y})$, one may expand the log likelihood quadratically in $\boldsymbol{\phi}$ around the maximum given by $\boldsymbol{\phi}^{\star}(\boldsymbol{\theta})$ (i.e. the Laplace approximation):

\begin{align}
\tilde{\mathcal{L}}(\mathbf{y}|\boldsymbol{\theta}) &\simeq \tilde{\mathcal{L}}_{PL}(\mathbf{y}|\boldsymbol{\theta})
\underbrace{
(2\pi)^{M/2} |H_{\phi\phi}(\boldsymbol{\theta})|^{-1/2}
}_{R(\boldsymbol{\theta})},
\label{eqn:loglikePL}
\end{align}

where $M$ is the number of nuisance parameters and $H_{\phi\phi}(\boldsymbol{\theta})$ is the negative Hessian of $\log\pdf(\mathbf{y}|\boldsymbol{\theta},\boldsymbol{\phi})$ i.e. the likelihood function. Here, we have assumed uniform priors on $\boldsymbol{\phi}$ of widths $\Delta_j$, broad enough to enclose the conditional likelihood, such that $\pdf(\boldsymbol{\phi})=\prod_j\Delta_j^{-1}$ is a constant that we absorb into $R$. Now, the posterior is simply

\begin{align}
\pdf(\boldsymbol{\theta}|\mathbf{y}) \propto \pdf_{PL}(\boldsymbol{\theta}|\mathbf{y}) R(\boldsymbol{\theta}).
\label{eqn:posteriorPL}
\end{align}

This reveals that the pseudo-posterior is scaled by the factor $R(\boldsymbol{\theta})$, indicating that the pseudo-posterior may be distorted from the true posterior, reflecting the missing curvature term.

In what follows, we consider the case where the nuisance model is linear in $\boldsymbol{\phi}$ and thus can be characterized by a design matrix $\mathbf{X}$, such that $\mathbf{g}(\boldsymbol{\phi}) = \mathbf{X} \boldsymbol{\phi}$. Although this assumption may seem restrictive, it is often possible to locally approximate nuisance trends as a linear Taylor series. Accordingly, one may write in matrix form that $\mathbf{y} = \mathbf{Z}(\boldsymbol{\theta}) \boldsymbol{\phi} + \boldsymbol{\epsilon}$, where $\mathbf{Z}(\boldsymbol{\theta}) = \mathbf{F}(\boldsymbol{\theta}) \mathbf{X}$ and $\mathbf{F}(\boldsymbol{\theta}) = \mathrm{diag}(f_1(\boldsymbol{\theta}),...,f_n(\boldsymbol{\theta}))$. The Hessian is now

\begin{align}
H_{\phi\phi}(\boldsymbol{\theta}) &= \mathbf{Z}(\boldsymbol{\theta})^T \mathbf{C}^{-1} \mathbf{Z}(\boldsymbol{\theta}),
\label{eqn:hessian}
\end{align}

where $\mathbf{C}$ is the covariance matrix of the data. For such a linear model, the log-likelihood is exactly quadratic in $\boldsymbol{\phi}$ and so Equation~(\ref{eqn:loglikePL}) is exact (e.g. \citealt{bretthorst:1988}). Our PL implementation first normalizes the observed fluxes by the astrophysical model before solving for $\hat{\boldsymbol{\phi}}$. Accordingly, the ``data'' becomes $\tilde{\mathbf{y}} = \mathbf{F}^{-1}\mathbf{y}$ and we perform linear regression on $\tilde{\mathbf{y}} = \mathbf{X} \boldsymbol{\phi} + \boldsymbol{\tilde{\epsilon}}$ where $\boldsymbol{\tilde{\epsilon}} = \mathbf{F}^{-1}\boldsymbol{\epsilon}$.

We make the additional assumption that $\boldsymbol{\tilde{\epsilon}}$ is well-approximated as homoscedastic in our time series, which is typical of photometric time series from a survey mission like \textit{Kepler} or \textit{TESS}. Mathematically, then, we have $\boldsymbol{\tilde{\epsilon}} \sim \mathcal{N}(0,\sigma'^2\mathbf{I})$. This is a good approximation because, for formal errors $\sigma_i$ that are approximately constant, $\tilde{\sigma}_i = \sigma_i/f_i$, and $f_i$ departs from unity by at most the transit depth, $\delta$, which is typically at the percent level or below. Strictly, then, $\boldsymbol{\tilde{\epsilon}}$ is homoscedastic only to $\mathcal{O}(\delta)$. Under these conditions, the normal equation yields $\hat{\boldsymbol{\phi}}(\boldsymbol{\theta}) = [\mathbf{X}^T \mathbf{X}]^{-1} \mathbf{X}^T \tilde{\mathbf{y}}$ (which, strictly, coincides with the maximum-likelihood solution $\boldsymbol{\phi}^{\star}(\boldsymbol{\theta})$ only to $\mathcal{O}(\delta)$; however, since $\log\mathcal{L}$ is stationary at $\boldsymbol{\phi}^{\star}$, the resulting error in $\log\mathcal{L}$ is second order in $\delta$ and negligible) and the Hessian becomes\footnote{
First note that since $\tilde{\boldsymbol{\epsilon}} = \mathbf{F}^{-1} \boldsymbol{\epsilon}$, then $\tilde{\mathbf{C}} = \mathrm{Var}(\tilde{\epsilon}) = \mathbf{F}^{-1} \mathrm{Var}(\epsilon) \mathbf{F}^{-1} = \mathbf{F}^{-1} \mathbf{C} \mathbf{F}^{-1}$. Accordingly, $\mathbf{C} = \mathbf{F} \tilde{\mathbf{C}} \mathbf{F}$ and $\mathbf{C}^{-1} = \mathbf{F}^{-1} \tilde{\mathbf{C}}^{-1} \mathbf{F}^{-1}$ (since $\mathbf{F}$ is diagonal and positive definite).
Now, starting from $H_{\phi\phi}(\boldsymbol{\theta}) = \mathbf{Z}(\boldsymbol{\theta})^T \mathbf{C}^{-1} \mathbf{Z}(\boldsymbol{\theta})$ (Equation~\ref{eqn:hessian}), this is fully expanded as $H_{\phi\phi}(\boldsymbol{\theta}) = (\mathbf{F}\mathbf{X})^T (\mathbf{F}^{-1} \tilde{\mathbf{C}}^{-1} \mathbf{F}^{-1}) (\mathbf{F}\mathbf{X})$. Since $\mathbf{F}$ is diagonal, then $\mathbf{F}^T = \mathbf{F}$ and we can cancel $\mathbf{F}^{-1} \mathbf{F}$ on both sides to give $H_{\phi\phi}(\boldsymbol{\theta}) = \mathbf{X}^T \tilde{\mathbf{C}}^{-1} \mathbf{X}$.
} $H_{\phi\phi}(\boldsymbol{\theta}) = \mathbf{X}^T \tilde{\mathbf{C}}^{-1} \mathbf{X} = \sigma'^{-2} \mathbf{X}^T \mathbf{X}$. Accordingly, the Hessian and thus also $R$ is independent of $\boldsymbol{\theta}$ to $\mathcal{O}(\delta)$. More precisely, since only in-transit points are affected, $-\tfrac{1}{2}\log|H_{\phi\phi}|$ changes by of order $M f_{\mathrm{in}}\Delta\delta$ for a change $\Delta\delta$ in depth, where $f_{\mathrm{in}}$ is the fraction of points in transit and $M$ is the number of nuisance parameters. Across the width of the posterior, $\Delta\delta\sim\sigma_\delta$, this is typically $\ll1$ (e.g. ${\sim}0.02$ for $M=1000$, $f_{\mathrm{in}}=0.2$, $\sigma_\delta=10^{-4}$), and so the pseudo-posterior is nearly exact.

We remind the reader that this conclusion relies on i) the nuisance model being linear in $\boldsymbol{\phi}$, ii) the noise becoming approximately homoscedastic after normalization, and iii) the noise properties being fixed rather than fitted; when any of these fail, $H_{\phi\phi}$ generally acquires non-trivial $\boldsymbol{\theta}$-dependence.

\subsection{Bayes Factors}
\label{sub:bayesfactors}

Profile likelihoods are perhaps most useful when performing nested sampling, since computational cost scales aggressively with dimensionality \citep{handley:2015}. Users of nested sampling are typically seeking a marginal likelihood (Bayesian evidence) in addition to the posteriors, and thus we consider here the impact on this metric. The evidence and pseudo-evidence are defined as

\begin{align}
\mathcal{Z} &= \int \tilde{\mathcal{L}}(\mathbf{y}|\boldsymbol{\theta}) \pdf(\boldsymbol{\theta})\,\mathrm{d}\boldsymbol{\theta},\\
\mathcal{Z}_{PL} &= \int \tilde{\mathcal{L}}_{PL}(\mathbf{y}|\boldsymbol{\theta}) \pdf(\boldsymbol{\theta})\,\mathrm{d}\boldsymbol{\theta}.
\end{align}

Making use of Equation~(\ref{eqn:loglikePL}), we can thus write that

\begin{align}
\mathcal{Z} &= \mathcal{Z}_{PL} \frac{ \int \tilde{\mathcal{L}}_{PL}(\mathbf{y}|\boldsymbol{\theta}) R(\boldsymbol{\theta}) \pdf(\boldsymbol{\theta})\,\mathrm{d}\boldsymbol{\theta} }{ \int \tilde{\mathcal{L}}_{PL}(\mathbf{y}|\boldsymbol{\theta}) \pdf(\boldsymbol{\theta})\,\mathrm{d}\boldsymbol{\theta} },\nonumber\\
\mathcal{Z} &= \mathcal{Z}_{PL} \bar{R},
\end{align}

where $\bar{R}$ is the pseudo-posterior average of $R(\boldsymbol{\theta})$. Accordingly, when comparing two models using the same design matrix and priors for the nuisance terms, $\bar{R}_1$ and $\bar{R}_2$ will be nearly identical and thus the Bayes factor between two models will hold:

\begin{align}
\frac{\mathcal{Z}_{PL,1}}{\mathcal{Z}_{PL,2}} &\simeq \frac{\mathcal{Z}_1}{\mathcal{Z}_2} \frac{ \cancel{\bar{R}} }{ \cancel{\bar{R}} }.
\end{align}

Since $R$ is only independent of $\boldsymbol{\theta}$ to $\mathcal{O}(\delta)$, this holds to within of order $M f_{\mathrm{in}}\Delta\delta$ in $\ln\mathcal{Z}$, where $\Delta\delta$ is the difference in depth between the two models; this is negligible for modest $M$, but can reach order unity when comparing a transit to a no-transit model across many epochs (e.g. $M=1000$, $f_{\mathrm{in}}=0.2$, $\delta=0.01$). Where this error is non-negligible, profile likelihoods should not be used to compute Bayesian evidences.

\subsection{Extending to GPs with GLS}
\label{sub:GPs}

Thus far, we have assumed independent Gaussian (white) noise, but often time series include time correlated noise (e.g. stellar granulation or instrumental systematics) - often accounted for using a Gaussian process, GP \citep{rasmussen:2006,gibson:2012,foremanmackey:2017}. In such cases, the noise follows $\boldsymbol{\epsilon} \sim \mathcal{N}(\mathbf{0},\mathbf{C}(\boldsymbol{\alpha}))$, where the covariance matrix $\mathbf{C}$ is comprised of the formal errors plus a kernel function, which itself depends on a set of hyper-parameters $\boldsymbol{\alpha}$ (e.g. an amplitude, a timescale and a jitter term). The log-likelihood generalizes Equation~(\ref{eqn:loglike}) to

\begin{align}
\log\mathcal{L} &= -\frac{n}{2}\log(2\pi) - \tfrac{1}{2}\log|\mathbf{C}(\boldsymbol{\alpha})| - \tfrac{1}{2}\,\mathbf{r}^T \mathbf{C}(\boldsymbol{\alpha})^{-1}\mathbf{r},
\label{eqn:loglikeGP}
\end{align}

with $\mathbf{r} = \mathbf{y} - \mathbf{Z}(\boldsymbol{\theta})\boldsymbol{\phi}$ as before. Crucially, $\log\mathcal{L}$ remains exactly quadratic in $\boldsymbol{\phi}$, and so profiling still reduces to a linear solve, but now via generalized least squares (GLS):

\begin{align}
\boldsymbol{\phi}^{\star}(\boldsymbol{\theta},\boldsymbol{\alpha}) &= \big[\mathbf{Z}^T \mathbf{C}^{-1} \mathbf{Z}\big]^{-1} \mathbf{Z}^T \mathbf{C}^{-1} \mathbf{y},
\label{eqn:GLS}
\end{align}

and the Hessian of Equation~(\ref{eqn:hessian}) carries over unchanged, $H_{\phi\phi} = \mathbf{Z}^T \mathbf{C}^{-1} \mathbf{Z}$. If the hyper-parameters are held fixed, then all of the arguments of Section~\ref{sub:pseudoposts} apply directly: after normalizing by the astrophysical model, $H_{\phi\phi} = \mathbf{X}^T \tilde{\mathbf{C}}^{-1} \mathbf{X}$ depends on $\boldsymbol{\theta}$ only at $\mathcal{O}(\delta)$, and the pseudo-posterior is again nearly exact. The extra computational cost is that of applying $\mathbf{C}^{-1}$ to the $M$ columns of $\mathbf{Z}$, which is $\mathcal{O}(nM)$ for the scalable kernels of \citet{foremanmackey:2017}, and is further reduced if the GP is independent between epochs, since $\mathbf{C}$ is then block diagonal and each epoch is solved separately.

However, GP hyper-parameters are more typically sampled \textit{alongside} $\boldsymbol{\theta}$, which violates one of our conditions. Since $H_{\phi\phi}$ depends on $\boldsymbol{\alpha}$ through $\mathbf{C}$ at order unity, not just at $\mathcal{O}(\delta)$, the factor $R$ in Equation~(\ref{eqn:loglikePL}) is no longer approximately constant. To illustrate the consequence of this, consider the simplest case of $\mathbf{C} = s^2\mathbf{C}_0$, for which $H_{\phi\phi} \propto s^{-2}$ and thus $R \propto s^{M}$. Omitting $R$ therefore penalizes larger noise amplitudes by a factor $s^{-M}$, biasing $s$ low by a fraction of approximately $1-\sqrt{1-M/n}$. This is the well-known downward bias of maximum-likelihood variance estimates in the presence of fitted linear terms \citep{neyman:1948,patterson:1971}. For the example of Section~\ref{sec:example} ($n=417$, $M=60$), the bias would be ${\simeq}7$\%, roughly twice the statistical uncertainty on $s$, and an underestimated noise amplitude in turn leads to overconfident transit parameters.

Fortunately, the remedy is both exact and essentially free. For a linear nuisance model, Equation~(\ref{eqn:loglikePL}) holds exactly, and so one simply retains the log-determinant term when sampling,

\begin{align}
\log\tilde{\mathcal{L}}(\mathbf{y}|\boldsymbol{\theta},\boldsymbol{\alpha}) &= \log\mathcal{L}(\mathbf{y}|\boldsymbol{\theta},\boldsymbol{\alpha},\boldsymbol{\phi}^{\star}) - \tfrac{1}{2}\log\big|\mathbf{Z}^T\mathbf{C}^{-1}\mathbf{Z}\big| + \mathrm{const},
\label{eqn:REML}
\end{align}

which recovers full marginalization over $\boldsymbol{\phi}$ (under the broad uniform priors assumed above) for any $\boldsymbol{\theta}$ and $\boldsymbol{\alpha}$. This is the restricted (or residual) maximum likelihood of \citet{patterson:1971} and \citet{harville:1974}, and is equivalent to the analytic marginalization of linear parameters described by \citet{bretthorst:1988}. Since the GLS solve of Equation~(\ref{eqn:GLS}) already requires a Cholesky factorization $\mathbf{Z}^T\mathbf{C}^{-1}\mathbf{Z} = \mathbf{L}\mathbf{L}^T$, the additional term is simply $\log|\mathbf{Z}^T\mathbf{C}^{-1}\mathbf{Z}| = 2\sum_j \log L_{jj}$, a sum over $M$ numbers. Thus, profiling extends naturally to GP likelihoods, with the single amendment that Equation~(\ref{eqn:REML}) should be used whenever the noise hyper-parameters are fitted.

\section{Example Application}
\label{sec:example}

To demonstrate the potential gain of profiling in transit fits, we here offer an example application using \kepler\ data of HAT-P-7\,b \citep{pal:2008}. We downloaded the long-cadence \kepler\ DR25 \citep{thompson:2018} PDC-SAP \citep{stumpe:2012} photometry for HAT-P-7\,b and truncate the time series to within $\pm1.5T_{14}$\,hours around the expected times of transit, assuming a linear ephemeris and adopting the NASA Exoplanet Archive (NEA) best-reported values \citep{christiansen:2025}. For each epoch, we assume any residual long-term trends can be accounted for with a three-parameter quadratic polynomial. Note that the purpose of what follows is not to claim improved parameters for HAT-P-7\,b, merely to demonstrate the computational benefit of profiling - hence we do not concern ourselves with optimizing the detrending function. The advantage of the polynomial trend model is that it is linear with respect to the polynomial coefficients, and thus well-suited for profiling.

For the transit model, we use the elementary transit solution of \citet{elementary:2027}, implemented in the Apple-silicon GPU optimized package \elome\ (see \elomeGit) assuming a spherical planet and hybrid2 limb darkening, bounding the limb darkening coefficients to the physical simplex following \citet{q1q2:2013}. For the fits, we use an MCMC algorithm with a stretch sampler following \citet{goodman:2010}, similar to the popular \emcee\ package \citep{emcee:2013} but instead performed using \anvil\ (see \anvilGit) - which is again optimized for Apple-silicon GPU. The 29.4\,minute exposure times are accounted for by splitting at the contacts follows \citet{agol:2020}, although we replace the Simpson method integration with integrate  Gauss-Legendre.

We took the first 20 transit epochs (with points in-transit) in the full \kepler\ time series and fit them with our combined transit plus trend model. For $N$ epochs, each with three quadratic trend terms, we thus have $3N$ trend parameters - so up to 60 nuisance terms. For the transit, we used the common seven-parameter set of ratio-of-radii ($R_P/R_{\star}$), scaled semi-major axis ($a/R_{\star}$), impact parameter ($b$), orbital period ($P$), transit mid-time ($\tau$), and the two hybrid2 limb darkening coefficients ($q_1$ \& $q_2$). For $N=20$, and without profiling, we thus have 67 free parameters. Each quarter's PDC-SAP flux is normalized by its median, so the trend model multiplies the transit as $1+\sum_j c_j L_j(x)$; in the fully sampled fits, each coefficient $c_j$ is assigned a uniform prior on $[-0.002, 0.002]$, which we checked comfortably encloses its likelihood.

Since some of the transit parameters share strong and curved degeneracies, especially $a/R_{\star}$ and $b$ \citep{carter:2008}, we decided to use \anvil's normalizing flow feature, which pre-trains a set of algebraic transforms aimed at re-parameterizing the inputs into a nearly Gaussian proxy set (see \citealt{papamakarios:2019}). We then ran the fits for $N=1,2,...,19,20$ transit epochs until we hit $\hat{R}<1.1$ \citep{gelman:1992}, which we acknowledge is higher than one would want in a real-world analysis but suffice for this paper's goal of studying computational efficiency. We then repeated the full suite of fits but with a single change - profiling linear terms, thereby dropping the dimensionality to just 7 free parameters. All fits were run on a 2024 Macbook Pro (M4 Pro). 

\begin{figure}
\begin{center}
\includegraphics[width=\columnwidth,angle=0,clip=true]{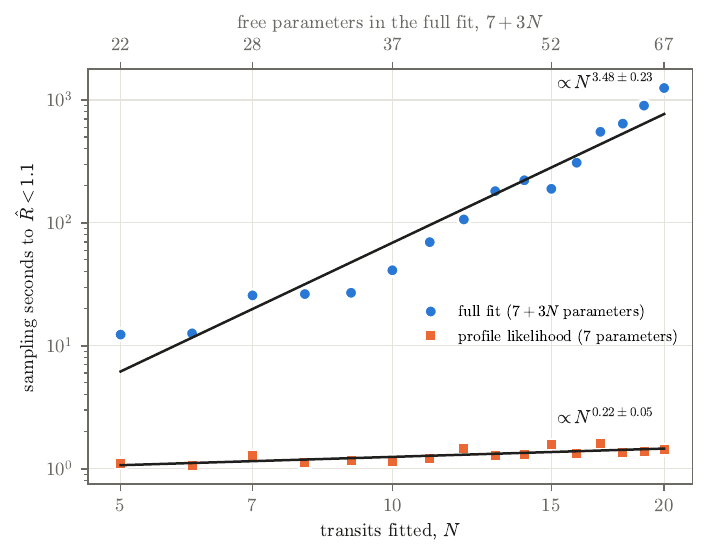}
\caption{
Comparison of the wall-time for a stretch-move MCMC to reach $\hat{R}<1.1$ when fitting \kepler\ transits of HAT-P-7\,b. Each epoch is modeled as a product of a quadratic trend and a 7-parameter transit model, thus producing $67$ free parameters for $N=20$ transits. Without profiling (blue points), sampling the large parameter volume comes at enormous computational expense. Profiling (orange points) the linear (the quadratic coefficients) greatly reduces this cost, by a factor of 878 for $N=20$ for example.
}
\label{fig:timings}
\end{center}
\end{figure}

The timing results are plotted in Figure~\ref{fig:timings}. For $N=20$ transit epochs without profiling (featuring 67 free parameters), \anvil\ took 1249\,seconds to reach $\hat{R}<1.1$, whereas this became just 1.42\,seconds with profiling turned on - a speed-up of 878 times. Indeed, without profiling, the approximate scaling of our required wall-time was a crushing $N^{3.5}$. With profiling, the scaling is almost flat. Thus, from a computational perspective, there can be little doubt of the enormous benefit of dimensional reduction via profiling.

\begin{figure}
\begin{center}
\includegraphics[width=\columnwidth,angle=0,clip=true]{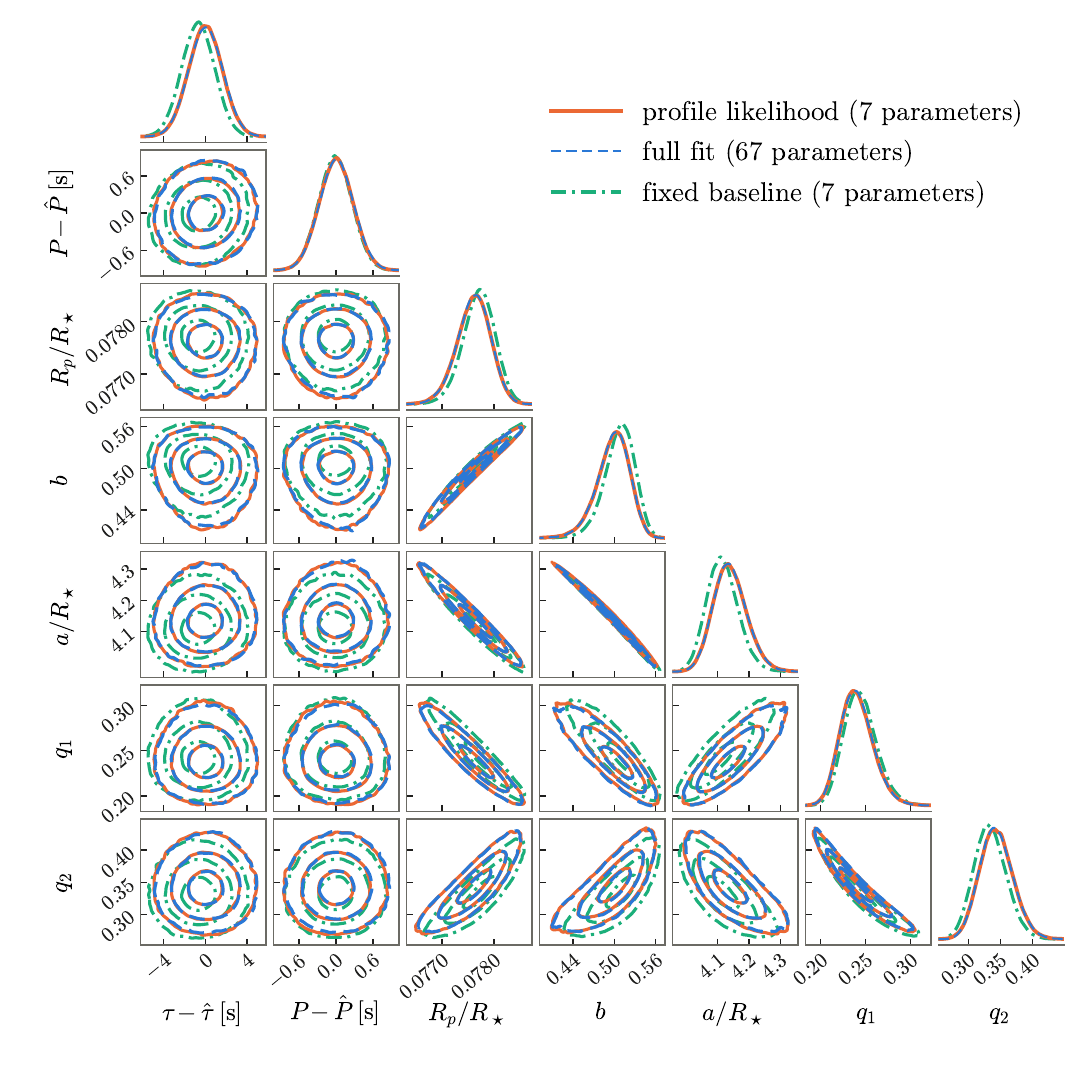}
\caption{
Corner plot of the joint posterior of the transit parameters of $N=20$ epochs of HAT-P-7\,b, using \kepler. The blue dashed lines correspond to a full 67 parameter MCMC, spanning the 7 transit parameters shown and 60 trend parameters (3 per epoch). The orange solid lines correspond to an MCMC whicn profiles out the linear trend terms and runs 878 times faster, yet still matches the fully sampled version. Green dot-dashed contours correspond to pre-whitening the data rather than jointly fitting, leading to a noticeable distortion.
}
\label{fig:corner}
\end{center}
\end{figure}

However, this is of course completely expected. The real question is whether a joint posterior derived with profiling is approximately equal to that without i.e. full sampling? As shown in Figure~\ref{fig:corner}, the agreement is indeed indistinguishable, as expected. Over the seven transit parameters, the two posteriors' means differ by a Mahalanobis distance of 0.03 (in units of the profile-likelihood covariance), below the ${\simeq}$0.045 expected from Monte Carlo noise alone given the full fit's effective sample size; marginal widths agree to within 1.6\%, and the Gaussian KL divergence is 0.006 nats. We also note that the evidences, computed using bridge sampling, differ by $\ln\mathcal{Z} - \ln\mathcal{Z}{PL} = -315.039 \pm 0.006$, which is in agreement with the prediction of Equation~(\ref{eqn:loglikePL}), $\ln\bar{R} \simeq \ln R(\hat{\boldsymbol{\theta}}) = -315.034$, computed from the per-epoch Hessians $H{\phi\phi}$ and the uniform coefficient priors of width $\Delta_j = 0.004$.

Despite the results above, one might question if profiling is really necessary - perhaps one can simply pre-whiten the data instead? Indeed, one might be confused about whether that is somehow equivalent to profiling (it is not). To see this, we took the $N=20$ case again but masked the transits and then used linear least squares to fit a quadratic trend to each out-of-transit section. We then treat the quadratic coefficients as fixed during a new 7-parameter MCMC fit. The results are shown in dot-dashed green in Figure~\ref{fig:corner}, where a noticeable offset is apparent. For the fixed-baseline fit, the means differ from the full-fit posterior by a Mahalanobis distance of 1.69 (in units of the full-fit covariance), roughly 40 times the ${\simeq}$0.045 expected from Monte Carlo noise alone; individual parameters shift by up to 0.47$\sigma$, marginal widths are up to 7\% too narrow, and the Gaussian KL divergence is 1.8 nats. However, we emphasize that the exact numbers are not what matters; the key point is that the joint posterior is no longer equivalent. How much distortion will occur will be sensitive to data and trend models adopted.

\section{Discussion}
\label{sec:discussion}

In this short paper, we have investigated the use of profile likelihoods (PL) as a modification to conventional Bayesian inference (applicable to both MCMC and NS), in order to greatly reduce the effective dimensionality of high dimensional problems, and thereby reduce computational cost. A consequence of using PL, much like other approximate schemes \citep{cranmer:2020}, is that the joint posterior is not formally equivalent to that which would be obtained under full, conventional Bayesian inference. However, we have shown (see Section~\ref{sec:theory}) that, under certain conditions, the ``pseudo-posteriors'' determined with profiling are nearly exact, and that Bayes factors computed from the ``pseudo-evidence'' (between models sharing the same nuisance design matrix and priors) are preserved up to a correction of order $M f_{\rm in}\Delta\delta$ in $\ln\mathcal{Z}$. These conditions are:

\begin{itemize}
\item The nuisance model is linear in the profiled parameters (i.e. we can form a design matrix, $\mathbf{X}$).
\item The noise is approximately homoscedastic after normalizing by the astrophysical model.
\item The noise properties are fixed rather than fitted.
\item The priors on the profiled parameters are broad (effectively uniform) compared to their conditional likelihood.
\end{itemize}

We have verified the equivalence of the pseudo-posteriors to those derived using conventional MCMC in the real-world problem of fitting a multi-epoch exoplanet transit light curve (HAT-P-7\,b) with low-frequency trends that can be approximated as a polynomial (see Section~\ref{sec:example}).

The crucial advantage of profiling over pre-whitening is that the derived transit posterior is approximately equivalent to that which would have been obtained with full sampling and marginalization. As we saw in Section~\ref{sec:example}, the same is not true for pre-whitening. Pre-whitening does not correctly propagate the trend parameter uncertainties and covariances, and ultimately risks underestimated transit parameter uncertainties as well as systematically offset best estimates.

In this sense, profiling is very nearly a computational free lunch. Under the conditions stated above, one obtains transit posteriors that closely approximate full marginalization over the trends, with an MCMC dimensionality equal to that of pre-whitening. The only cost is the per-sample linear solver. In our experiment with $N=20$ transits, the computational cost of the linear solver is small (${\sim}20$\%) compared to the transit model evaluation, but of course one's mileage will vary depending on their specific problem. Thus, we encourage transit modelers to consider profiling in their fits, to both improve their accuracy versus pre-whitening, and reduce costs versus full sampling.

\begin{acknowledgments}
% pulled Nov 16th
The author acknowledges support from NASA via awards \#80NSSC23K1313 and JWST-GO-06491.004.
The author also acknowledges the generous support of Benjamin Zigrang, Brian Cartmell, Mike Hedlund, The Queen Road Foundation Inc, Tom Donkin, Aaron Davenport, Axel Nimmerjahn, Chad Souter, Craig Frederick, Douglas Daughaday, Emerson Garland, Jason Rockett, Josh Alley, Leigh Deacon, Marcus Gillette, Marisol Adler, Mark Elliott, Mathew Farabee, Mike Browne, Oscar Buitrago, Philip Johnston, Ryan Provost, Steve Larter, Tristan Zajonc, Warren Smith, Andrew Schoen, Benjamin Kingston, Jason Bryant, Liam MacFarlane, Michael Simmons, Nicholas De Haan, Paul Borisoff, Richard Williams, Stephen Lee, Steven Patterson \& Zachary Danielson.

%MAST/Kepler
This paper includes data collected by the \kepler\ mission and obtained from the MAST data archive at the Space Telescope Science Institute (STScI). Funding to US Institutions for the \kepler\ mission was provided by the NASA Science Mission Directorate. STScI is operated by the Association of Universities for Research in Astronomy, Inc., under NASA contract NAS5–26555.

%NEA
This research has made use of the NASA Exoplanet Archive, which is operated by the California Institute of Technology, under contract with the National Aeronautics and Space Administration under the Exoplanet Exploration Program.

\end{acknowledgments}

\facilities{\kepler mission}

\software{\elome,
          \anvil,
          NumPy \citep{numpy:2020},
          SciPy \citep{scipy:2020},
          mpmath \citep{mpmath:2023},
          Matplotlib \citep{matplotlib:2007},
		  ArviZ \citep{arviz:2026}.}

{\large\it AI Disclosure:} This paper was written by humans. AI tools were used to check algebraic derivations, to verify the author's statements about the prior literature, to suggest improvements to the language of the manuscript and plots. The GAI tool used was Claude Opus 5.5 (Anthropic). All derivations, citations and text were checked by the author, and responsibility for the final manuscript lies entirely with the author.

\section*{Acknowledgements}

Special thanks to donors to the Cool Worlds Lab, without whom this kind of research would not be possible:
Benjamin Zigrang, Brian Cartmell, Mike Hedlund, The Queen Road Foundation Inc, Tom Donkin, Aaron Davenport, Axel Nimmerjahn, Chad Souter, Craig Frederick, Douglas Daughaday, Emerson Garland, Jason Rockett, Josh Alley, Leigh Deacon, Marcus Gillette, Marisol Adler, Mark Elliott, Mathew Farabee, Mike Browne, Oscar Buitrago, Philip Johnston, Ryan Provost, Steve Larter, Tristan Zajonc, Warren Smith, Andrew Schoen, Benjamin Kingston, Jason Bryant, Liam MacFarlane, Michael Simmons, Nicholas De Haan, Paul Borisoff, Richard Williams, Stephen Lee, Steven Patterson \& Zachary Danielson.

\bibliography{manuscript}{}

@article{metropolis:1953,
    author = {Metropolis, Nicholas and Rosenbluth, Arianna W. and Rosenbluth, Marshall N. and Teller, Augusta H. and Teller, Edward},
    title = {Equation of State Calculations by Fast Computing Machines},
    journal = {The Journal of Chemical Physics},
    volume = {21},
    number = {6},
    pages = {1087-1092},
    year = {1953},
    month = {06},
    issn = {0021-9606},
    doi = {10.1063/1.1699114},
    url = {https://doi.org/10.1063/1.1699114},
    eprint = {https://pubs.aip.org/aip/jcp/article-pdf/21/6/1087/18802390/1087_1_online.pdf},
}

@ARTICLE{tegmark:2004,
       author = {{Tegmark}, Max and {Strauss}, Michael A. and {Blanton}, Michael R. and {Abazajian}, Kevork and {Dodelson}, Scott and {Sandvik}, Havard and {Wang}, Xiaomin and {Weinberg}, David H. and {Zehavi}, Idit and {Bahcall}, Neta A. and {Hoyle}, Fiona and {Schlegel}, David and {Scoccimarro}, Roman and {Vogeley}, Michael S. and {Berlind}, Andreas and {Budavari}, Tam{\'a}s and {Connolly}, Andrew and {Eisenstein}, Daniel J. and {Finkbeiner}, Douglas and {Frieman}, Joshua A. and {Gunn}, James E. and {Hui}, Lam and {Jain}, Bhuvnesh and {Johnston}, David and {Kent}, Stephen and {Lin}, Huan and {Nakajima}, Reiko and {Nichol}, Robert C. and {Ostriker}, Jeremiah P. and {Pope}, Adrian and {Scranton}, Ryan and {Seljak}, Uro{\v{s}} and {Sheth}, Ravi K. and {Stebbins}, Albert and {Szalay}, Alexander S. and {Szapudi}, Istv{\'a}n and {Xu}, Yongzhong and {Annis}, James and {Brinkmann}, J. and {Burles}, Scott and {Castander}, Francisco J. and {Csabai}, Istvan and {Loveday}, Jon and {Doi}, Mamoru and {Fukugita}, Masataka and {Gillespie}, Bruce and {Hennessy}, Greg and {Hogg}, David W. and {Ivezi{\'c}}, {\v{Z}}eljko and {Knapp}, Gillian R. and {Lamb}, Don Q. and {Lee}, Brian C. and {Lupton}, Robert H. and {McKay}, Timothy A. and {Kunszt}, Peter and {Munn}, Jeffrey A. and {O'Connell}, Liam and {Peoples}, John and {Pier}, Jeffrey R. and {Richmond}, Michael and {Rockosi}, Constance and {Schneider}, Donald P. and {Stoughton}, Christopher and {Tucker}, Douglas L. and {vanden Berk}, Daniel E. and {Yanny}, Brian and {York}, Donald G.},
        title = "{Cosmological parameters from SDSS and WMAP}",
      journal = {\prd},
         year = 2004,
        month = may,
       volume = {69},
       number = {10},
          eid = {103501},
        pages = {103501},
          doi = {10.1103/PhysRevD.69.103501},
archivePrefix = {arXiv},
       eprint = {astro-ph/0310723},
 primaryClass = {astro-ph},
       adsurl = {https://ui.adsabs.harvard.edu/abs/2004PhRvD..69j3501T}
}

@ARTICLE{heavens:2017,
       author = {{Heavens}, Alan and {Fantaye}, Yabebal and {Mootoovaloo}, Arrykrishna and {Eggers}, Hans and {Hosenie}, Zafiirah and {Kroon}, Steve and {Sellentin}, Elena},
        title = "{Marginal Likelihoods from Monte Carlo Markov Chains}",
      journal = {arXiv e-prints},
         year = 2017,
        month = apr,
          eid = {arXiv:1704.03472},
        pages = {arXiv:1704.03472},
          doi = {10.48550/arXiv.1704.03472},
archivePrefix = {arXiv},
       eprint = {1704.03472},
 primaryClass = {stat.CO},
       adsurl = {https://ui.adsabs.harvard.edu/abs/2017arXiv170403472H}
}

@ARTICLE{dunkley:2005,
       author = {{Dunkley}, Joanna and {Bucher}, Martin and {Ferreira}, Pedro G. and {Moodley}, Kavilan and {Skordis}, Constantinos},
        title = "{Fast and reliable Markov chain Monte Carlo technique for cosmological parameter estimation}",
      journal = {\mnras},
         year = 2005,
        month = jan,
       volume = {356},
       number = {3},
        pages = {925-936},
          doi = {10.1111/j.1365-2966.2004.08464.x},
archivePrefix = {arXiv},
       eprint = {astro-ph/0405462},
 primaryClass = {astro-ph},
       adsurl = {https://ui.adsabs.harvard.edu/abs/2005MNRAS.356..925D}
}

@article{roberts:2002,
    author = {Roberts, Gareth O. and Rosenthal, Jeffrey S.},
    title = {Optimal Scaling of Discrete Approximations to Langevin Diffusions},
    journal = {Journal of the Royal Statistical Society Series B: Statistical Methodology},
    volume = {60},
    number = {1},
    pages = {255-268},
    year = {2002},
    month = {01},
    issn = {1369-7412},
    doi = {10.1111/1467-9868.00123},
    url = {https://doi.org/10.1111/1467-9868.00123},
    eprint = {https://academic.oup.com/jrsssb/article-pdf/60/1/255/49589077/jrsssb_60_1_255.pdf},
}

@ARTICLE{beskos:2010,
       author = {{Beskos}, Alexandros and {Pillai}, Natesh S. and {Roberts}, Gareth O. and {Sanz-Serna}, Jesus M. and {Stuart}, Andrew M.},
        title = "{Optimal tuning of the Hybrid Monte-Carlo Algorithm}",
      journal = {arXiv e-prints},
         year = 2010,
        month = jan,
          eid = {arXiv:1001.4460},
        pages = {arXiv:1001.4460},
          doi = {10.48550/arXiv.1001.4460},
archivePrefix = {arXiv},
       eprint = {1001.4460},
 primaryClass = {math.PR},
       adsurl = {https://ui.adsabs.harvard.edu/abs/2010arXiv1001.4460B}
}

@article{roberts:1996,
 ISSN = {13507265},
 URL = {http://www.jstor.org/stable/3318418},
 author = {Gareth O. Roberts and Richard L. Tweedie},
 journal = {Bernoulli},
 number = {4},
 pages = {341--363},
 publisher = {International Statistical Institute (ISI) and Bernoulli Society for Mathematical Statistics and Probability},
 title = {Exponential Convergence of Langevin Distributions and Their Discrete Approximations},
 urldate = {2026-01-20},
 volume = {2},
 year = {1996}
}

@ARTICLE{duane:1987,
       author = {{Duane}, Simon and {Kennedy}, A.~D. and {Pendleton}, Brian J. and {Roweth}, Duncan},
        title = "{Hybrid Monte Carlo}",
      journal = {Physics Letters B},
         year = 1987,
        month = sep,
       volume = {195},
       number = {2},
        pages = {216-222},
          doi = {10.1016/0370-2693(87)91197-X},
       adsurl = {https://ui.adsabs.harvard.edu/abs/1987PhLB..195..216D}
}

@article{skilling:2006,
  author  = {Skilling, John},
  title   = {Nested sampling for general Bayesian computation},
  journal = {Bayesian Analysis},
  volume  = {1},
  number  = {4},
  pages   = {833--859},
  year    = {2006},
  month   = dec
}

@ARTICLE{allison:2014,
       author = {{Allison}, Rupert and {Dunkley}, Joanna},
        title = "{Comparison of sampling techniques for Bayesian parameter estimation}",
      journal = {\mnras},
         year = 2014,
        month = feb,
       volume = {437},
       number = {4},
        pages = {3918-3928},
          doi = {10.1093/mnras/stt2190},
archivePrefix = {arXiv},
       eprint = {1308.2675},
 primaryClass = {astro-ph.IM},
       adsurl = {https://ui.adsabs.harvard.edu/abs/2014MNRAS.437.3918A}
}

@article{cranmer:2020,
author = {Kyle Cranmer  and Johann Brehmer  and Gilles Louppe },
title = {The frontier of simulation-based inference},
journal = {Proceedings of the National Academy of Sciences},
volume = {117},
number = {48},
pages = {30055-30062},
year = {2020},
doi = {10.1073/pnas.1912789117},
URL = {https://www.pnas.org/doi/abs/10.1073/pnas.1912789117},
eprint = {https://www.pnas.org/doi/pdf/10.1073/pnas.1912789117}}

@ARTICLE{line:2013,
       author = {{Line}, Michael R. and {Knutson}, Heather and {Deming}, Drake and {Wilkins}, Ashlee and {Desert}, Jean-Michel},
        title = "{A Near-infrared Transmission Spectrum for the Warm Saturn HAT-P-12b}",
      journal = {\apj},
         year = 2013,
        month = dec,
       volume = {778},
       number = {2},
          eid = {183},
        pages = {183},
          doi = {10.1088/0004-637X/778/2/183},
archivePrefix = {arXiv},
       eprint = {1310.4796},
 primaryClass = {astro-ph.EP},
       adsurl = {https://ui.adsabs.harvard.edu/abs/2013ApJ...778..183L}
}

@ARTICLE{kreidberg:2014,
       author = {{Kreidberg}, Laura and {Bean}, Jacob L. and {D{\'e}sert}, Jean-Michel and {Benneke}, Bj{\"o}rn and {Deming}, Drake and {Stevenson}, Kevin B. and {Seager}, Sara and {Berta-Thompson}, Zachory and {Seifahrt}, Andreas and {Homeier}, Derek},
        title = "{Clouds in the atmosphere of the super-Earth exoplanet GJ1214b}",
      journal = {\nat},
         year = 2014,
        month = jan,
       volume = {505},
       number = {7481},
        pages = {69-72},
          doi = {10.1038/nature12888},
archivePrefix = {arXiv},
       eprint = {1401.0022},
 primaryClass = {astro-ph.EP},
       adsurl = {https://ui.adsabs.harvard.edu/abs/2014Natur.505...69K}
}

@article{deming:2013,
doi = {10.1088/0004-637X/774/2/95},
url = {https://doi.org/10.1088/0004-637X/774/2/95},
year = {2013},
month = {aug},
publisher = {The American Astronomical Society},
volume = {774},
number = {2},
pages = {95},
author = {Deming, Drake and Wilkins, Ashlee and McCullough, Peter and Burrows, Adam and Fortney, Jonathan J. and Agol, Eric and Dobbs-Dixon, Ian and Madhusudhan, Nikku and Crouzet, Nicolas and Desert, Jean-Michel and Gilliland, Ronald L. and Haynes, Korey and Knutson, Heather A. and Line, Michael and Magic, Zazralt and Mandell, Avi M. and Ranjan, Sukrit and Charbonneau, David and Clampin, Mark and Seager, Sara and Showman, Adam P.},
title = {INFRARED TRANSMISSION SPECTROSCOPY OF THE EXOPLANETS HD 209458b AND XO-1b USING THE WIDE FIELD CAMERA-3 ON THE HUBBLE SPACE TELESCOPE},
journal = {The Astrophysical Journal}
}

@INPROCEEDINGS{skilling:2004,
       author = {{Skilling}, John},
        title = "{Nested Sampling}",
    booktitle = {Bayesian Inference and Maximum Entropy Methods in Science and Engineering: 24th International Workshop on Bayesian Inference and Maximum Entropy Methods in Science and Engineering},
         year = 2004,
       editor = {{Fischer}, Rainer and {Preuss}, Roland and {Toussaint}, Udo Von},
       series = {American Institute of Physics Conference Series},
       volume = {735},
        month = nov,
    publisher = {AIP},
        pages = {395-405},
          doi = {10.1063/1.1835238},
       adsurl = {https://ui.adsabs.harvard.edu/abs/2004AIPC..735..395S}
}

@ARTICLE{handley:2015,
       author = {{Handley}, W.~J. and {Hobson}, M.~P. and {Lasenby}, A.~N.},
        title = "{polychord: nested sampling for cosmology.}",
      journal = {\mnras},
         year = 2015,
        month = jun,
       volume = {450},
        pages = {L61-L65},
          doi = {10.1093/mnrasl/slv047},
archivePrefix = {arXiv},
       eprint = {1502.01856},
 primaryClass = {astro-ph.CO},
       adsurl = {https://ui.adsabs.harvard.edu/abs/2015MNRAS.450L..61H}
}

@article{fisher:1922,
author = {Fisher, R. A. },
title = {On the mathematical foundations of theoretical statistics},
journal = {Philosophical Transactions of the Royal Society of London. Series A, Containing Papers of a Mathematical or Physical Character},
volume = {222},
number = {594-604},
pages = {309-368},
year = {1922},
doi = {10.1098/rsta.1922.0009},

URL = {https://royalsocietypublishing.org/doi/abs/10.1098/rsta.1922.0009},
eprint = {https://royalsocietypublishing.org/doi/pdf/10.1098/rsta.1922.0009}
}

@article{fisher:1925, title={Theory of Statistical Estimation}, volume={22}, DOI={10.1017/S0305004100009580}, number={5}, journal={Mathematical Proceedings of the Cambridge Philosophical Society}, author={Fisher, R. A.}, year={1925}, pages={700–725}}

@book{davison:2003, place={Cambridge}, series={Cambridge Series in Statistical and Probabilistic Mathematics}, title={Statistical Models}, publisher={Cambridge University Press}, author={Davison, A. C.}, year={2003}, collection={Cambridge Series in Statistical and Probabilistic Mathematics}}

@ARTICLE{kundurthy:2011,
       author = {{Kundurthy}, P. and {Agol}, E. and {Becker}, A.~C. and {Barnes}, R. and {Williams}, B. and {Mukadam}, A.},
        title = "{APOSTLE Observations of GJ 1214b: System Parameters and Evidence for Stellar Activity}",
      journal = {\apj},
         year = 2011,
        month = apr,
       volume = {731},
       number = {2},
          eid = {123},
        pages = {123},
          doi = {10.1088/0004-637X/731/2/123},
archivePrefix = {arXiv},
       eprint = {1012.1180},
 primaryClass = {astro-ph.EP},
       adsurl = {https://ui.adsabs.harvard.edu/abs/2011ApJ...731..123K}
}

@ARTICLE{teachey:2018,
       author = {{Teachey}, A. and {Kipping}, D.~M. and {Schmitt}, A.~R.},
        title = "{HEK. VI. On the Dearth of Galilean Analogs in Kepler, and the Exomoon Candidate Kepler-1625b I}",
      journal = {\aj},
         year = 2018,
        month = jan,
       volume = {155},
       number = {1},
          eid = {36},
        pages = {36},
          doi = {10.3847/1538-3881/aa93f2},
archivePrefix = {arXiv},
       eprint = {1707.08563},
 primaryClass = {astro-ph.EP},
       adsurl = {https://ui.adsabs.harvard.edu/abs/2018AJ....155...36T}
}

@ARTICLE{cousins:2024,
       author = {{Cousins}, Robert D. and {Wasserman}, Larry},
        title = "{PHYSTAT Informal Review: Marginalizing versus Profiling of Nuisance Parameters}",
      journal = {arXiv e-prints},
         year = 2024,
        month = apr,
          eid = {arXiv:2404.17180},
        pages = {arXiv:2404.17180},
          doi = {10.48550/arXiv.2404.17180},
archivePrefix = {arXiv},
       eprint = {2404.17180},
 primaryClass = {physics.data-an},
       adsurl = {https://ui.adsabs.harvard.edu/abs/2024arXiv240417180C}
}

@INPROCEEDINGS{reid:2003,
       author = {{Reid}, Nancy},
        title = "{Likelihood Inference in the Presence of Nuisance Parameters}",
    booktitle = {Statistical Problems in Particle Physics, Astrophysics, and Cosmology},
         year = 2003,
       editor = {{Lyons}, L. and {Mount}, R. and {Reitmeyer}, R.},
        month = jan,
        pages = {265},
          doi = {10.48550/arXiv.physics/0312079},
archivePrefix = {arXiv},
       eprint = {physics/0312079},
 primaryClass = {physics.data-an},
       adsurl = {https://ui.adsabs.harvard.edu/abs/2003sppp.conf..265R}
}

@ARTICLE{nygaard:2023,
       author = {{Nygaard}, Andreas and {Holm}, Emil Brinch and {Hannestad}, Steen and {Tram}, Thomas},
        title = "{Fast and effortless computation of profile likelihoods using CONNECT}",
      journal = {\jcap},
         year = 2023,
        month = nov,
       volume = {2023},
       number = {11},
          eid = {064},
        pages = {064},
          doi = {10.1088/1475-7516/2023/11/064},
archivePrefix = {arXiv},
       eprint = {2308.06379},
 primaryClass = {astro-ph.CO},
       adsurl = {https://ui.adsabs.harvard.edu/abs/2023JCAP...11..064N}
}

@ARTICLE{herold:2025,
       author = {{Herold}, Laura and {Ferreira}, Elisa G.~M. and {Heinrich}, Lukas},
        title = "{Profile likelihoods in cosmology: When, why, and how illustrated with {\ensuremath{\Lambda}}CDM, massive neutrinos, and dark energy}",
      journal = {\prd},
         year = 2025,
        month = apr,
       volume = {111},
       number = {8},
          eid = {083504},
        pages = {083504},
          doi = {10.1103/PhysRevD.111.083504},
archivePrefix = {arXiv},
       eprint = {2408.07700},
 primaryClass = {astro-ph.CO},
       adsurl = {https://ui.adsabs.harvard.edu/abs/2025PhRvD.111h3504H}
}

@ARTICLE{planck:2014,
       author = {{Planck Collaboration} and {Ade}, P.~A.~R. and {Aghanim}, N. and {Arnaud}, M. and {Ashdown}, M. and {Aumont}, J. and {Baccigalupi}, C. and {Banday}, A.~J. and {Barreiro}, R.~B. and {Bartlett}, J.~G. and {Battaner}, E. and {Benabed}, K. and {Benoit-L{\'e}vy}, A. and {Bernard}, J. -P. and {Bersanelli}, M. and {Bielewicz}, P. and {Bobin}, J. and {Bonaldi}, A. and {Bond}, J.~R. and {Bouchet}, F.~R. and {Burigana}, C. and {Cardoso}, J. -F. and {Catalano}, A. and {Chamballu}, A. and {Chiang}, H.~C. and {Christensen}, P.~R. and {Clements}, D.~L. and {Colombi}, S. and {Colombo}, L.~P.~L. and {Couchot}, F. and {Cuttaia}, F. and {Danese}, L. and {Davies}, R.~D. and {Davis}, R.~J. and {de Bernardis}, P. and {de Rosa}, A. and {de Zotti}, G. and {Delabrouille}, J. and {Dickinson}, C. and {Diego}, J.~M. and {Dole}, H. and {Donzelli}, S. and {Dor{\'e}}, O. and {Douspis}, M. and {Dupac}, X. and {En{\ss}lin}, T.~A. and {Eriksen}, H.~K. and {Finelli}, F. and {Forni}, O. and {Frailis}, M. and {Franceschi}, E. and {Galeotta}, S. and {Galli}, S. and {Ganga}, K. and {Giard}, M. and {Giraud-H{\'e}raud}, Y. and {Gonz{\'a}lez-Nuevo}, J. and {G{\'o}rski}, K.~M. and {Gregorio}, A. and {Gruppuso}, A. and {Hansen}, F.~K. and {Harrison}, D.~L. and {Henrot-Versill{\'e}}, S. and {Hern{\'a}ndez-Monteagudo}, C. and {Herranz}, D. and {Hildebrandt}, S.~R. and {Hivon}, E. and {Hobson}, M. and {Holmes}, W.~A. and {Hornstrup}, A. and {Hovest}, W. and {Huffenberger}, K.~M. and {Jaffe}, A.~H. and {Jaffe}, T.~R. and {Jones}, W.~C. and {Juvela}, M. and {Keih{\"a}nen}, E. and {Keskitalo}, R. and {Kisner}, T.~S. and {Kneissl}, R. and {Knoche}, J. and {Knox}, L. and {Kunz}, M. and {Kurki-Suonio}, H. and {Lagache}, G. and {L{\"a}hteenm{\"a}ki}, A. and {Lamarre}, J. -M. and {Lasenby}, A. and {Lawrence}, C.~R. and {Leonardi}, R. and {Liddle}, A. and {Liguori}, M. and {Lilje}, P.~B. and {Linden-V{\o}rnle}, M. and {L{\'o}pez-Caniego}, M. and {Lubin}, P.~M. and {Mac{\'\i}as-P{\'e}rez}, J.~F. and {Maffei}, B. and {Maino}, D. and {Mandolesi}, N. and {Maris}, M. and {Martin}, P.~G. and {Mart{\'\i}nez-Gonz{\'a}lez}, E. and {Masi}, S. and {Massardi}, M. and {Matarrese}, S. and {Mazzotta}, P. and {Melchiorri}, A. and {Mendes}, L. and {Mennella}, A. and {Migliaccio}, M. and {Mitra}, S. and {Miville-Desch{\^e}nes}, M. -A. and {Moneti}, A. and {Montier}, L. and {Morgante}, G. and {Munshi}, D. and {Murphy}, J.~A. and {Naselsky}, P. and {Nati}, F. and {Natoli}, P. and {Noviello}, F. and {Novikov}, D. and {Novikov}, I. and {Oxborrow}, C.~A. and {Pagano}, L. and {Pajot}, F. and {Paoletti}, D. and {Pasian}, F. and {Perdereau}, O. and {Perotto}, L. and {Perrotta}, F. and {Pettorino}, V. and {Piacentini}, F. and {Piat}, M. and {Pierpaoli}, E. and {Pietrobon}, D. and {Plaszczynski{\ensuremath{*}}}, S. and {Pointecouteau}, E. and {Polenta}, G. and {Popa}, L. and {Pratt}, G.~W. and {Puget}, J. -L. and {Rachen}, J.~P. and {Rebolo}, R. and {Reinecke}, M. and {Remazeilles}, M. and {Renault}, C. and {Ricciardi}, S. and {Riller}, T. and {Ristorcelli}, I. and {Rocha}, G. and {Rosset}, C. and {Roudier}, G. and {Rouill{\'e} d'Orfeuil}, B. and {Rubi{\~n}o-Mart{\'\i}n}, J.~A. and {Rusholme}, B. and {Sandri}, M. and {Savelainen}, M. and {Savini}, G. and {Spencer}, L.~D. and {Spinelli}, M. and {Starck}, J. -L. and {Sureau}, F. and {Sutton}, D. and {Suur-Uski}, A. -S. and {Sygnet}, J. -F. and {Tauber}, J.~A. and {Terenzi}, L. and {Toffolatti}, L. and {Tomasi}, M. and {Tristram}, M. and {Tucci}, M. and {Umana}, G. and {Valenziano}, L. and {Valiviita}, J. and {Van Tent}, B. and {Vielva}, P. and {Villa}, F. and {Wade}, L.~A. and {Wandelt}, B.~D. and {White}, M. and {Yvon}, D. and {Zacchei}, A. and {Zonca}, A.},
        title = "{Planck intermediate results. XVI. Profile likelihoods for cosmological parameters}",
      journal = {\aap},
         year = 2014,
        month = jun,
       volume = {566},
          eid = {A54},
        pages = {A54},
          doi = {10.1051/0004-6361/201323003},
archivePrefix = {arXiv},
       eprint = {1311.1657},
 primaryClass = {astro-ph.CO},
       adsurl = {https://ui.adsabs.harvard.edu/abs/2014A&A...566A..54P}
}

@ARTICLE{carter:2008,
       author = {{Carter}, Joshua A. and {Yee}, Jennifer C. and {Eastman}, Jason and {Gaudi}, B. Scott and {Winn}, Joshua N.},
        title = "{Analytic Approximations for Transit Light-Curve Observables, Uncertainties, and Covariances}",
      journal = {\apj},
         year = 2008,
        month = dec,
       volume = {689},
       number = {1},
        pages = {499-512},
          doi = {10.1086/592321},
archivePrefix = {arXiv},
       eprint = {0805.0238},
 primaryClass = {astro-ph},
       adsurl = {https://ui.adsabs.harvard.edu/abs/2008ApJ...689..499C}
}

@book{bretthorst:1988,
       author = {{Bretthorst}, G.~Larry},
        title = "{Bayesian Spectrum Analysis and Parameter Estimation}",
       series = {Lecture Notes in Statistics},
       volume = {48},
    publisher = {Springer-Verlag},
      address = {New York},
         year = 1988,
          doi = {10.1007/978-1-4684-9399-3}
}

@article{patterson:1971,
       author = {{Patterson}, H.~D. and {Thompson}, R.},
        title = "{Recovery of inter-block information when block sizes are unequal}",
      journal = {Biometrika},
         year = 1971,
       volume = {58},
       number = {3},
        pages = {545-554},
          doi = {10.1093/biomet/58.3.545}
}

@article{harville:1974,
       author = {{Harville}, David~A.},
        title = "{Bayesian inference for variance components using only error contrasts}",
      journal = {Biometrika},
         year = 1974,
       volume = {61},
       number = {2},
        pages = {383-385},
          doi = {10.1093/biomet/61.2.383}
}

@article{neyman:1948,
       author = {{Neyman}, J. and {Scott}, Elizabeth~L.},
        title = "{Consistent Estimates Based on Partially Consistent Observations}",
      journal = {Econometrica},
         year = 1948,
       volume = {16},
       number = {1},
        pages = {1-32},
          doi = {10.2307/1914288}
}

@ARTICLE{bridle:2002,
       author = {{Bridle}, S.~L. and {Crittenden}, R. and {Melchiorri}, A. and {Hobson}, M.~P. and {Kneissl}, R. and {Lasenby}, A.~N.},
        title = "{Analytic marginalization over CMB calibration and beam uncertainty}",
      journal = {\mnras},
         year = 2002,
       volume = {335},
       number = {4},
        pages = {1193-1200},
archivePrefix = {arXiv},
       eprint = {astro-ph/0112114}
}

@ARTICLE{hadzhiyska:2023,
       author = {{Hadzhiyska}, Boryana and {Wolz}, Kevin and {Azzoni}, Susanna and {Alonso}, David and {Garc{\'\i}a-Garc{\'\i}a}, Carlos and {Ruiz-Zapatero}, Jaime and {Slosar}, An{\v{z}}e},
        title = "{Cosmology with 6 parameters in the Stage-IV era: efficient marginalisation over nuisance parameters}",
      journal = {The Open Journal of Astrophysics},
         year = 2023,
archivePrefix = {arXiv},
       eprint = {2301.11895}
}

@ARTICLE{tchernyshyov:2019,
       author = {{Tchernyshyov}, Kirill},
        title = "{Analytic marginalization of absorption line continua}",
      journal = {arXiv e-prints},
         year = 2019,
archivePrefix = {arXiv},
       eprint = {1901.06416}
}

@ARTICLE{mandel:2002,
       author = {{Mandel}, Kaisey and {Agol}, Eric},
        title = "{Analytic Light Curves for Planetary Transit Searches}",
      journal = {\apjl},
         year = 2002,
        month = dec,
       volume = {580},
       number = {2},
        pages = {L171-L175},
          doi = {10.1086/345520},
archivePrefix = {arXiv},
       eprint = {astro-ph/0210099},
 primaryClass = {astro-ph},
       adsurl = {https://scixplorer.org/abs/2002ApJ...580L.171M}
}

@INPROCEEDINGS{seager:2003,
       author = {{Seager}, S. and {Mall{\'e}n-Ornelas}, G.},
        title = "{On the Unique Solution of Planet and Star Parameters from an Extrasolar Planet Transit Light Curve}",
    booktitle = {Scientific Frontiers in Research on Extrasolar Planets},
         year = 2003,
       editor = {{Deming}, Drake and {Seager}, Sara},
       series = {Astronomical Society of the Pacific Conference Series},
       volume = {294},
        month = jan,
        pages = {419-422},
       adsurl = {https://scixplorer.org/abs/2003ASPC..294..419S}
}

@ARTICLE{cubillos:2017,
       author = {{Cubillos}, Patricio and {Harrington}, Joseph and {Loredo}, Thomas J. and {Lust}, Nate B. and {Blecic}, Jasmina and {Stemm}, Madison},
        title = "{On Correlated-noise Analyses Applied to Exoplanet Light Curves}",
      journal = {\aj},
         year = 2017,
        month = jan,
       volume = {153},
       number = {1},
          eid = {3},
        pages = {3},
          doi = {10.3847/1538-3881/153/1/3},
archivePrefix = {arXiv},
       eprint = {1610.01336},
 primaryClass = {astro-ph.EP},
       adsurl = {https://scixplorer.org/abs/2017AJ....153....3C}
}

@ARTICLE{rustamkulov:2022,
       author = {{Rustamkulov}, Zafar and {Sing}, David K. and {Liu}, Rongrong and {Wang}, Ashley},
        title = "{Analysis of a JWST NIRSpec Lab Time Series: Characterizing Systematics, Recovering Exoplanet Transit Spectroscopy, and Constraining a Noise Floor}",
      journal = {\apjl},
         year = 2022,
        month = mar,
       volume = {928},
       number = {1},
          eid = {L7},
        pages = {L7},
          doi = {10.3847/2041-8213/ac5b6f},
archivePrefix = {arXiv},
       eprint = {2203.04173},
 primaryClass = {astro-ph.EP},
       adsurl = {https://scixplorer.org/abs/2022ApJ...928L...7R}
}

@ARTICLE{bakos:2010,
       author = {{Bakos}, G. {\'A}. and {Torres}, G. and {P{\'a}l}, A. and {Hartman}, J. and {Kov{\'a}cs}, G{\'e}za and {Noyes}, R.~W. and {Latham}, D.~W. and {Sasselov}, D.~D. and {Sip{\H{o}}cz}, B. and {Esquerdo}, G.~A. and et al.},
        title = "{HAT-P-11b: A Super-Neptune Planet Transiting a Bright K Star in the Kepler Field}",
      journal = {\apj},
         year = 2010,
        month = feb,
       volume = {710},
       number = {2},
        pages = {1724-1745},
          doi = {10.1088/0004-637X/710/2/1724},
archivePrefix = {arXiv},
       eprint = {0901.0282},
 primaryClass = {astro-ph.EP},
       adsurl = {https://scixplorer.org/abs/2010ApJ...710.1724B}
}

@article{berger:1999,
       author = {{Berger}, James~O. and {Liseo}, Brunero and {Wolpert}, Robert~L.},
        title = "{Integrated likelihood methods for eliminating nuisance parameters}",
      journal = {Statistical Science},
         year = 1999,
       volume = {14},
       number = {1},
        pages = {1-28},
          doi = {10.1214/ss/1009211804}
}

@ARTICLE{wright:2009,
       author = {{Wright}, J.~T. and {Howard}, A.~W.},
        title = "{Efficient Fitting of Multiplanet Keplerian Models to Radial Velocity and Astrometry Data}",
      journal = {\apjs},
         year = 2009,
       volume = {182},
       number = {1},
        pages = {205-215},
archivePrefix = {arXiv},
       eprint = {0904.3725}
}

@ARTICLE{pricewhelan:2017,
       author = {{Price-Whelan}, Adrian M. and {Hogg}, David W. and {Foreman-Mackey}, Daniel and {Rix}, Hans-Walter},
        title = "{The Joker: A Custom Monte Carlo Sampler for Binary-star and Exoplanet Radial Velocity Data}",
      journal = {\apj},
         year = 2017,
       volume = {837},
       number = {1},
          eid = {20},
archivePrefix = {arXiv},
       eprint = {1610.07602}
}

@ARTICLE{hogg:2020,
       author = {{Hogg}, David W. and {Price-Whelan}, Adrian M. and {Leistedt}, Boris},
        title = "{Data analysis recipes: Products of multivariate Gaussians in Bayesian inferences}",
      journal = {arXiv e-prints},
         year = 2020,
archivePrefix = {arXiv},
       eprint = {2005.14199}
}

@ARTICLE{pal:2008,
       author = {{P{\'a}l}, A. and {Bakos}, G. {\'A}. and {Torres}, G. and {Noyes}, R.~W. and {Latham}, D.~W. and {Kov{\'a}cs}, G{\'e}za and {Marcy}, G.~W. and {Fischer}, D.~A. and {Butler}, R.~P. and {Sasselov}, D.~D. and et al.},
        title = "{HAT-P-7b: An Extremely Hot Massive Planet Transiting a Bright Star in the Kepler Field}",
      journal = {\apj},
         year = 2008,
        month = jun,
       volume = {680},
       number = {2},
        pages = {1450-1456},
          doi = {10.1086/588010},
archivePrefix = {arXiv},
       eprint = {0803.0746},
 primaryClass = {astro-ph},
       adsurl = {https://scixplorer.org/abs/2008ApJ...680.1450P}
}

@ARTICLE{thompson:2018,
       author = {{Thompson}, Susan E. and {Coughlin}, Jeffrey L. and {Hoffman}, Kelsey and {Mullally}, Fergal and {Christiansen}, Jessie L. and {Burke}, Christopher J. and {Bryson}, Steve and {Batalha}, Natalie and {Haas}, Michael R. and {Catanzarite}, Joseph and et al.},
        title = "{Planetary Candidates Observed by Kepler. VIII. A Fully Automated Catalog with Measured Completeness and Reliability Based on Data Release 25}",
      journal = {\apjs},
         year = 2018,
        month = apr,
       volume = {235},
       number = {2},
          eid = {38},
        pages = {38},
          doi = {10.3847/1538-4365/aab4f9},
archivePrefix = {arXiv},
       eprint = {1710.06758},
 primaryClass = {astro-ph.EP},
       adsurl = {https://scixplorer.org/abs/2018ApJS..235...38T}
}

@ARTICLE{stumpe:2012,
       author = {{Stumpe}, Martin C. and {Smith}, Jeffrey C. and {Van Cleve}, Jeffrey E. and {Twicken}, Joseph D. and {Barclay}, Thomas S. and {Fanelli}, Michael N. and {Girouard}, Forrest R. and {Jenkins}, Jon M. and {Kolodziejczak}, Jeffery J. and {McCauliff}, Sean D. and et al.},
        title = "{Kepler Presearch Data Conditioning I{\textemdash}Architecture and Algorithms for Error Correction in Kepler Light Curves}",
      journal = {\pasp},
         year = 2012,
        month = sep,
       volume = {124},
       number = {919},
        pages = {985},
          doi = {10.1086/667698},
archivePrefix = {arXiv},
       eprint = {1203.1382},
 primaryClass = {astro-ph.IM},
       adsurl = {https://scixplorer.org/abs/2012PASP..124..985S}
}

@ARTICLE{christiansen:2025,
       author = {{Christiansen}, Jessie L. and {McElroy}, Douglas L. and {Harbut}, Marcy and {Ciardi}, David R. and {Crane}, Megan and {Good}, John and {Hardegree-Ullman}, Kevin K. and {Kesseli}, Aurora Y. and {Lund}, Michael B. and {Lynn}, Meca and et al.},
        title = "{The NASA Exoplanet Archive and Exoplanet Follow-up Observing Program: Data, Tools, and Usage}",
      journal = {\psj},
         year = 2025,
        month = aug,
       volume = {6},
       number = {8},
          eid = {186},
        pages = {186},
          doi = {10.3847/PSJ/ade3c2},
archivePrefix = {arXiv},
       eprint = {2506.03299},
 primaryClass = {astro-ph.EP},
       adsurl = {https://scixplorer.org/abs/2025PSJ.....6..186C}
}

@ARTICLE{elementary:2027,
       author = {{Kipping}, David},
        title = "{Elementary, My Dear Transit: Limb Darkened Transits of Oblate Planets as Elementary Functions}",
      journal = {arXiv e-prints},
         year = 2026,
        month = nov,
          eid = {arXiv:2612.00155},
        pages = {arXiv:2612.00155},
          doi = {10.48550/arXiv.2612.00155},
archivePrefix = {arXiv},
       eprint = {2612.00155},
 primaryClass = {astro-ph.EP},
       adsurl = {https://scixplorer.org/abs/2026arXiv261200155K}
}

@ARTICLE{q1q2:2013,
       author = {{Kipping}, David M.},
        title = "{Efficient, uninformative sampling of limb darkening coefficients for two-parameter laws}",
      journal = {\mnras},
         year = 2013,
        month = nov,
       volume = {435},
       number = {3},
        pages = {2152-2160},
          doi = {10.1093/mnras/stt1435},
archivePrefix = {arXiv},
       eprint = {1308.0009},
 primaryClass = {astro-ph.SR},
       adsurl = {https://scixplorer.org/abs/2013MNRAS.435.2152K}
}

@ARTICLE{goodman:2010,
       author = {{Goodman}, Jonathan and {Weare}, Jonathan},
        title = "{Ensemble samplers with affine invariance}",
      journal = {Communications in Applied Mathematics and Computational Science},
         year = 2010,
        month = jan,
       volume = {5},
       number = {1},
        pages = {65-80},
          doi = {10.2140/camcos.2010.5.65},
       adsurl = {https://scixplorer.org/abs/2010CAMCS...5...65G}
}

@ARTICLE{emcee:2013,
       author = {{Foreman-Mackey}, Daniel and {Hogg}, David W. and {Lang}, Dustin and {Goodman}, Jonathan},
        title = "{emcee: The MCMC Hammer}",
      journal = {\pasp},
         year = 2013,
        month = mar,
       volume = {125},
       number = {925},
        pages = {306},
          doi = {10.1086/670067},
archivePrefix = {arXiv},
       eprint = {1202.3665},
 primaryClass = {astro-ph.IM},
       adsurl = {https://scixplorer.org/abs/2013PASP..125..306F}
}

@ARTICLE{agol:2020,
       author = {{Agol}, Eric and {Luger}, Rodrigo and {Foreman-Mackey}, Daniel},
        title = "{Analytic Planetary Transit Light Curves and Derivatives for Stars with Polynomial Limb Darkening}",
      journal = {\aj},
         year = 2020,
        month = mar,
       volume = {159},
       number = {3},
          eid = {123},
        pages = {123},
          doi = {10.3847/1538-3881/ab4fee},
archivePrefix = {arXiv},
       eprint = {1908.03222},
 primaryClass = {astro-ph.EP},
       adsurl = {https://scixplorer.org/abs/2020AJ....159..123A}
}

@ARTICLE{papamakarios:2019,
       author = {{Papamakarios}, George and {Nalisnick}, Eric and {Jimenez Rezende}, Danilo and {Mohamed}, Shakir and {Lakshminarayanan}, Balaji},
        title = "{Normalizing Flows for Probabilistic Modeling and Inference}",
      journal = {arXiv e-prints},
         year = 2019,
        month = dec,
          eid = {arXiv:1912.02762},
        pages = {arXiv:1912.02762},
          doi = {10.48550/arXiv.1912.02762},
archivePrefix = {arXiv},
       eprint = {1912.02762},
 primaryClass = {stat.ML},
       adsurl = {https://scixplorer.org/abs/2019arXiv191202762P}
}

@article{gelman:1992,
  author  = {Gelman, Andrew and Rubin, Donald B.},
  title   = {Inference from Iterative Simulation Using Multiple Sequences},
  journal = {Statistical Science},
  year    = {1992},
  volume  = {7},
  number  = {4},
  pages   = {457--472},
  doi     = {10.1214/ss/1177011136},
  url     = {https://doi.org/10.1214/ss/1177011136}
}

@article{arviz:2026,
doi = {10.21105/joss.09889},
url = {https://doi.org/10.21105/joss.09889},
year = {2026},
publisher = {The Open Journal},
volume = {11},
number = {119},
pages = {9889},
author = {Martin, Osvaldo A. and Abril-Pla, Oriol and Deklerk, Jordan and Axen, Seth D. and Carroll, Colin and Hartikainen, Ari and Vehtari, Aki},
title = {ArviZ: a modular and flexible library for exploratory analysis of Bayesian models},
journal = {Journal of Open Source Software}}

@ARTICLE{numpy:2020,
       author = {{Harris}, Charles R. and {Millman}, K. Jarrod and {van der Walt}, St{\'e}fan J. and {Gommers}, Ralf and {Virtanen}, Pauli and {Cournapeau}, David and {Wieser}, Eric and {Taylor}, Julian and {Berg}, Sebastian and {Smith}, Nathaniel J. and et al.},
        title = "{Array programming with NumPy}",
      journal = {\nat},
         year = 2020,
        month = sep,
       volume = {585},
       number = {7825},
        pages = {357-362},
          doi = {10.1038/s41586-020-2649-2},
archivePrefix = {arXiv},
       eprint = {2006.10256},
 primaryClass = {cs.MS},
       adsurl = {https://ui.adsabs.harvard.edu/abs/2020Natur.585..357H}
}

@ARTICLE{scipy:2020,
       author = {{Virtanen}, Pauli and {Gommers}, Ralf and {Oliphant}, Travis E. and {Haberland}, Matt and {Reddy}, Tyler and {Cournapeau}, David and {Burovski}, Evgeni and {Peterson}, Pearu and {Weckesser}, Warren and {Bright}, Jonathan and et al.},
        title = "{SciPy 1.0: fundamental algorithms for scientific computing in Python}",
      journal = {Nature Methods},
         year = 2020,
        month = feb,
       volume = {17},
        pages = {261-272},
          doi = {10.1038/s41592-019-0686-2},
archivePrefix = {arXiv},
       eprint = {1907.10121},
 primaryClass = {cs.MS},
       adsurl = {https://ui.adsabs.harvard.edu/abs/2020NaMet..17..261V}
}

@ARTICLE{matplotlib:2007,
  author={Hunter, John D.},
  journal={Computing in Science and Engineering}, 
  title={Matplotlib: A 2D Graphics Environment}, 
  year={2007},
  volume={9},
  number={3},
  pages={90-95},
  doi={10.1109/MCSE.2007.55}
}

@MISC{mpmath:2023,
       author = {{Johansson}, Fredrik and {Steinberg}, Vinzent and {Kirpichev}, Sergey B and {Kuhlman}, Kristopher L. and {Meurer}, Aaron and {{\v{C}}ert{\'\i}k}, Ond{\v{r}}ej and {Van Horsen}, Case and {Masson}, Paul and {Arias De Reyna}, Juan and {Hartmann}, Timo and et al.},
        title = "{mpmath: a Python library for arbitrary-precision floating-point arithmetic}",
         year = 2017,
        month = sep,
          eid = {10.5281/zenodo.1476881},
          doi = {10.5281/zenodo.1476881},
      version = {1.0.0},
    publisher = {Zenodo},
       adsurl = {https://ui.adsabs.harvard.edu/abs/2017zndo...1476881J}
}

@book{rasmussen:2006,
       author = {{Rasmussen}, Carl~Edward and {Williams}, Christopher~K.~I.},
        title = "{Gaussian Processes for Machine Learning}",
    publisher = {MIT Press},
      address = {Cambridge, MA},
         year = 2006,
         isbn = {026218253X}
}

@ARTICLE{gibson:2012,
       author = {{Gibson}, N.~P. and {Aigrain}, S. and {Roberts}, S. and {Evans}, T.~M. and {Osborne}, M. and {Pont}, F.},
        title = "{A Gaussian process framework for modelling instrumental systematics: application to transmission spectroscopy}",
      journal = {\mnras},
         year = 2012,
       volume = {419},
       number = {3},
        pages = {2683-2694},
          doi = {10.1111/j.1365-2966.2011.19915.x},
archivePrefix = {arXiv},
       eprint = {1109.3251}
}

@ARTICLE{foremanmackey:2017,
       author = {{Foreman-Mackey}, Daniel and {Agol}, Eric and {Ambikasaran}, Sivaram and {Angus}, Ruth},
        title = "{Fast and Scalable Gaussian Process Modeling with Applications to Astronomical Time Series}",
      journal = {\aj},
         year = 2017,
       volume = {154},
       number = {6},
          eid = {220},
        pages = {220},
          doi = {10.3847/1538-3881/aa9332},
archivePrefix = {arXiv},
       eprint = {1703.09710}
}
\bibliographystyle{aasjournalv7_surnames_only}

%% This command is needed to show the entire author+affiliation list when
%% the collaboration and author truncation commands are used.  It has to
%% go at the end of the manuscript.
%\allauthors

%% Include this line if you are using the \added, \replaced, \deleted
%% commands to see a summary list of all changes at the end of the article.
%\listofchanges

\end{document}